\documentclass[11pt]{article}
\usepackage[margin=1in]{geometry}
\usepackage[T1]{fontenc}
\usepackage{amsmath,amssymb,amsthm,mathtools}
\usepackage{booktabs,array}
\usepackage[ruled,vlined,linesnumbered]{algorithm2e}
\usepackage{tikz}
\usetikzlibrary{arrows.meta,positioning,fit,backgrounds,calc}
\usepackage{xcolor}
\PassOptionsToPackage{hyphens}{url}
\usepackage[colorlinks=true,linkcolor=blue!60!black,citecolor=green!45!black,urlcolor=blue!60!black]{hyperref}
\usepackage[capitalize,nameinlink,noabbrev]{cleveref}
\newtheorem{theorem}{Theorem}[section]
\newtheorem{lemma}[theorem]{Lemma}
\newtheorem{proposition}[theorem]{Proposition}

\theoremstyle{definition}
\newtheorem{definition}[theorem]{Definition}

\crefname{fact}{Fact}{Facts}
\newcommand{\Anc}{A}

\newcommand{\CA}{\operatorname{CA}}

\newcommand{\tO}{\widetilde{O}}
\newcommand{\polylog}{\operatorname{polylog}}

\title{All-Pairs LCA in DAGs in Matrix Multiplication Time}

\author{Ce Jin\thanks{UC Berkeley. cejin@berkeley.edu. Supported by the Miller Research Fellowship at the Miller Institute for Basic Research in Science, UC Berkeley.}
\and
Virginia Vassilevska Williams\thanks{MIT. virgi@mit.edu.
Supported by the National Science Foundation under NSF Grant CCF-2330048, the Binational Science Foundation under BSF Grant 2024233, and by a Simons Investigator Award.}
}
\begin{document}
\maketitle
\begin{abstract}
A lowest common ancestor (LCA) of two vertices $u$ and $v$ of a directed acyclic graph (DAG) is a common ancestor of $u$ and $v$ that reaches no other common ancestor of $u$ and $v$.
In the \emph{All-Pairs LCA} problem, one is given an $n$-vertex DAG and must find an LCA of every pair of vertices, or report that the pair has no common ancestor.

The \emph{All-Pairs LCA} problem has been studied for over two decades, starting with Bender, Pemmasani, Skiena and Sumazin [SODA'01]. It is at least as hard as Boolean matrix multiplication, yet all previous algorithms were polynomially slower than matrix multiplication.
The algorithm of Grandoni, Italiano, {\L}ukasiewicz, Parotsidis and Uzna\'nski [SODA'21] would run in $\approx n^{2.366}$ time even with the recent breakthrough bounds on square and rectangular matrix multiplication.

We give a deterministic algorithm for All-Pairs LCA that runs in $n^{\omega + o(1)} = n^{9/4 + o(1)}$ time, where $\omega = 9/4$ is the matrix multiplication exponent. This is optimal up to subpolynomial factors unless Boolean matrix multiplication can be solved in $n^{\omega - \Omega(1)}$ time.
\par\medskip

\textbf{AI disclosure:} The main algorithm was discovered autonomously by GPT 6.2 Astra and then simplified by GPT 6.3 Astra.
Then, with assistance from GPT 6.3 Astra and Claude Opus 5.5, the authors rewrote the proofs to improve readability.
\end{abstract}

\section{Introduction}
Let $G = (V, E)$ be a directed acyclic graph (DAG) on $n$ vertices.
For $v, a \in V$, we say $a$ is an \emph{ancestor} of $v$ if $a$ can reach $v$ in $G$, i.e., $a = v$ or $G$ contains a path from $a$ to $v$.
A \emph{lowest common ancestor} (LCA) of $u$ and $v$ is a common ancestor $a$ of $u$ and $v$ such that no other common ancestor of $u$ and $v$ is reachable from $a$.
In the special case where $G$ is a rooted tree, every pair of vertices has a unique LCA, and answering LCA queries in trees is one of the classical problems in algorithm design: after linear-time preprocessing, every query can be answered in constant time \cite{AhoHU73,HarelT84,SchieberV88,BenderFC00}.
In a general DAG, a pair of vertices may have no common ancestor or many LCAs. LCAs in DAGs arise, for instance, when implementing inheritance and type hierarchies in programming languages \cite{AitKaciBLN89,DucournauH87} and when analyzing genealogies and phylogenetic networks; see \cite{BenderFCPSS05,FischerH10} for more applications.

We study the \emph{All-Pairs LCA} problem: given a DAG $G$ on $n$ vertices, find an LCA of every pair of vertices $(u, v)$, or report that $u$ and $v$ have no common ancestor.

\paragraph*{Prior work on All-Pairs LCA.}
Nyk\"anen and Ukkonen \cite{NykanenU94} asked whether this problem can be solved in truly subcubic time.
Bender, Pemmasani, Skiena and Sumazin \cite{BenderPSS01,BenderFCPSS05} gave the first such algorithm, running in $O(n^{(\omega + 3)/2 + o(1)})$ time, where $\omega$ is the exponent of square matrix multiplication.
Kowaluk and Lingas \cite{KowalukL05} observed that the common ancestor of $u$ and $v$ that comes last in a topological order is an LCA,
and thereby reduced All-Pairs LCA to the Maximum Witness Product problem;\footnote{Given Boolean matrices $A$ and $B$, the \emph{Maximum Witness Product} problem asks to find, for each pair $(i, j)$, the largest index $k$ such that $A[i, k] = B[k, j] = 1$, or report that no such index exists.}
this gave an $n^{2 + 1/(4 - \omega) + o(1)}$-time algorithm.
Czumaj, Kowaluk and Lingas \cite{CzumajKL07} then solved Maximum Witness Product in $n^{2 + \lambda + o(1)}$ time, where $\lambda$ satisfies $\omega(1, \lambda, 1) = 1 + 2 \lambda$ and $\omega(a, b, c)$ denotes the exponent of rectangular matrix multiplication.

All the bounds above are $\Omega(n^{2.5})$ even if $\omega = 2$. This barrier was first broken by Grandoni, Italiano, {\L}ukasiewicz, Parotsidis and Uzna\'nski \cite{GrandoniILPU21}.
They decomposed the transitive closure of the input DAG into chains and antichains,
and handled the chains with $(\max, \min)$-products\footnote{For matrices $A$ and $B$, their \emph{$(\max, \min)$-product} is the matrix $C$ with entries $C[i, j] = \max_k \min\{A[i, k], B[k, j]\}$.}
and the antichains with Boolean products (which can be solved faster than Maximum Witness Product).
Their algorithm runs in $n^{1 + 2x + o(1)}$ time where $x$ satisfies $3x = \omega(1, x, 1)$; this was $O(n^{2.447})$ with the matrix multiplication bounds of the time, and $n^{7/3 + o(1)}$ if $\omega = 2$.

On the other hand, All-Pairs LCA is at least as hard as Boolean matrix multiplication (BMM), as shown by the following folklore reduction (cf. \cite{BenderFCPSS05,CzumajKL07,MathialaganVX22}).
\begin{proposition}\label{prop:bmm}
If All-Pairs LCA on $n$-vertex DAGs can be solved in $T(n)$ time, then the Boolean product of two $n \times n$ matrices can be computed in $T(3n) + O(n^2)$ time.
\end{proposition}
\begin{proof}
Given Boolean $n \times n$ matrices $A$ and $B$, construct a DAG on the vertices $a_1, \ldots, a_n$, $b_1, \ldots, b_n$ and $c_1, \ldots, c_n$.
For each $k$, add edges from $b_k$ to every $a_i$ with $A[i, k] = 1$ and to every $c_j$ with $B[k, j] = 1$.
Then $a_i$ and $c_j$ have a common ancestor exactly when $(AB)[i, j] = 1$. Thus one call to All-Pairs LCA and $O(n^2)$ additional work suffice to compute $AB$.
\end{proof}

Since the fastest known Boolean matrix multiplication algorithm still runs in time $n^{\omega + o(1)}$, this runtime is also the best one can hope to achieve for All-Pairs LCA for now.
However, the question whether All-Pairs LCA can be solved in $n^{\omega + o(1)}$ time has remained open.

\paragraph{Recent developments in matrix multiplication.}
In the fall of 2026, the landscape of matrix multiplication changed dramatically. OpenAI introduced a new approach that combines degenerations of polynomial multiplication tensors with Strassen's asymptotic spectrum and proved $\omega \le 9/4$ \cite{OpenAI26a,OpenAI26b}.
Several authors quickly simplified this argument, made it constructive, or extended it to every field \cite{Lu26,AmanovBZ26,Pass26,Shpilka26,Filmus26,Li26,DoganLSW26}.
Uzna\'nski \cite{Uznanski26} and Amanov, van den Berg and Zuiddam \cite{AmanovBZ26} extended the analysis to rectangular matrix multiplication. In particular, they showed $\omega(1, k, 1) = 2$ for all $k \le 1/2$.
Most recently, OpenAI proved the matching lower bound $\omega = 9/4$ \cite{OpenAI26c}, and the rectangular bounds were also shown to be tight \cite{VassilevskaWilliams26}. For comparison, the best bounds before 2026 were $\omega < 2.371339$ and $\omega(1, 1/2, 1) \le 2.042776$ \cite{AlmanDVXXZ25}.

Plugging the new bounds into the previous All-Pairs LCA algorithms improves all of them, but they all remain polynomially slower than matrix multiplication; see \cref{tab:bounds}.

The Maximum Witness Product problem has an $n^{2.5 + o(1)}$-time algorithm by combining \cite{CzumajKL07} with the new rectangular bound $\omega(1, 1/2, 1) = 2$.
More recently, Alman, Nogler and Vassilevska Williams broke this barrier by giving an algorithm in time $O(n^{2.4998668})$ \cite{AlmanNV26}.
Through the reduction of \cite{KowalukL05}, this implies an algorithm for All-Pairs LCA with the same running time.

\begin{table}[t]
\centering
\small
\begin{tabular}{@{}lll@{}}
\toprule
Reference & Running time omitting $n^{o(1)}$ factors & Exponent today\\
\midrule
Bender et al. \cite{BenderPSS01,BenderFCPSS05} & $n^{(\omega + 3)/2}$ & $2.625$\\
Kowaluk and Lingas \cite{KowalukL05} & $n^{2 + 1/(4 - \omega)}$ & $2 + 4/7 \approx 2.571$\\
Czumaj, Kowaluk, and Lingas \cite{CzumajKL07} & $n^{2 + \lambda},\ \omega(1, \lambda, 1) = 1 + 2 \lambda$ & $2.5$\\
\cite{KowalukL05} $+$ faster Max-Witness Prod.\ \cite{AlmanNV26} & $n^{2.5 - \Omega(1)}$ & $2.4998668$\\
Grandoni et al. \cite{GrandoniILPU21} & $n^{1 + 2x},\ \omega(1, x, 1) = 3x$ & $(3 + \sqrt{3})/2 \approx 2.366$\\
Uzna\'nski \cite[Corollary~B.1]{UznanskiMinMax26} & $n^{1+2x - \varepsilon},\ \varepsilon > 0$, $\omega(1, x, 1) = 3x$ & $(3 + \sqrt{3})/2 - \varepsilon$\\
\textbf{This paper} & $n^{\omega}$ & $2.25$\\
\bottomrule
\end{tabular}
\caption{Algorithms for All-Pairs LCA in DAGs. The last column evaluates each bound with $\omega = 9/4$ and the rectangular bounds of \cite{Uznanski26,AmanovBZ26}.}\label{tab:bounds}
\end{table}

Uzna\'nski \cite{UznanskiMinMax26} recently obtained a faster algorithm for (max, min)-product between square and rectangular matrices.  Since the All-Pairs LCA algorithm of Grandoni et al.~\cite{GrandoniILPU21} used (max, min)-product as a subroutine, this improves their exponent by a small (unspecified) $\varepsilon>0$ (see detailed analysis in \cite[Corollary~B.1]{UznanskiMinMax26}).

\subsection{Our result}
We show that All-Pairs LCA can be solved in matrix multiplication time.
\begin{theorem}\label{thm:main}
There is a deterministic algorithm that, given an $n$-vertex DAG, finds an LCA of every pair of vertices that has a common ancestor, and reports all pairs that have none, in $n^{\omega + o(1)} = n^{9/4 + o(1)}$ time.
\end{theorem}
By \cref{prop:bmm}, \cref{thm:main} is optimal up to $n^{o(1)}$ factors unless Boolean matrix multiplication can be solved in $n^{\omega - \Omega(1)}$ time. In other words, up to subpolynomial factors, All-Pairs LCA is no harder than matrix multiplication and no easier than Boolean matrix multiplication.

Besides the bound $\omega \le 9/4$, our algorithm uses only the rectangular bound $\omega(1, 1/2, 1) = 2$ \cite{Uznanski26,AmanovBZ26}.

We remark that some parts of our algorithm have runtime $n^{9/4 + o(1)}$ under optimal parameter choices. In particular, if BMM turns out to have a (non-algebraic) faster algorithm in $n^{9/4 - \Omega(1)}$ time, it would not automatically yield an improvement for All-Pairs LCA through our algorithm.

\subsection{Technical overview}\label{sec:overview}
For $x,y\in V$, write $x \preceq y$ if $x$ can reach $y$. Compute the \emph{reachability matrix} (i.e., transitive closure) $R[u,v]=\mathbf{1}[u\preceq v]$ in $n^{\omega + o(1)} =n^{9/4 + o(1)} $ time via standard techniques.
In the same running time, one could also compute, for every pair $u,v\in V$, a common ancestor $a$ of that pair (if one exists), by computing the Boolean matrix product $R^{\top} R$ with witness reporting (\cref{lem:witness}).
Unfortunately, the common ancestors reported in this way may not be LCAs.

\paragraph{Scanning short intervals.}
To ``upgrade'' a common ancestor $a$ of $u,v$ to an LCA, we start with the following idea of Kowaluk, Lingas and Nowak~\cite{KowalukLN08}.
Consider the \emph{interval} $I(a, u) = \{z : a \preceq z \preceq u\}$.
Assuming we somehow know $I(a, u)$, we may scan it and find the \emph{topologically last} $z\in I(a,u)$ that still reaches $v$, which would be efficient for small $|I(a,u)|$. Then, $z$ must be an LCA of $u$ and $v$.

This idea motivates the following definition: we say a vertex pair $(u, v)$ is \emph{$k$-short} if some common ancestor $a$ of $u,v$ satisfies $|I(a, u)| \le k$ or $|I(a, v)| \le k$.

Our algorithm starts at $k = n^{1/4}$ and doubles $k$ from one iteration to the next. In each iteration, we find an LCA for each unanswered $k$-short pair.

For simplicity, we first focus on the initial iteration, where we want to handle $k$-short pairs with $k = n^{1/4}$. In this case, the time spent on scanning is $O(k)$ per vertex pair, with total time $O(kn^2)$ within the $n^{9/4+o(1)}$ budget.
However, the challenge is to efficiently compute the elements of these short intervals $I(a, u)$ (or $I(a, v)$) that we want to scan. Standard approaches based on $k$-sparse recovery would take
 $k n^{\omega + o(1)}$ time, which is too slow.\footnote{A more careful way to implement sparse measurements (see, e.g., \cite[Section~4]{BjorklundPVZ14}) takes $k n^{o(1)}$ products of dimensions $n \times (n/k) \times n$. This needs $n^{7/3 + o(1)}$ time using the latest rectangular matrix multiplication bounds \cite[Corollary~4.17]{AmanovBZ26}, still above our  $n^{9/4 + o(1)}$ budget.}
 To overcome this challenge, we will construct different sets of size at most $k$ that are cheaper to compute, so that scanning them in this way would still correctly yield LCAs for $(u,v)$.

\paragraph{Groups and scores.}
Fix $u\in V$ and consider $X_u = \{p \preceq u : |I(p, u)| \le k\}$. By symmetry, it suffices to consider the case where some common ancestor of $u,v$ belongs to $X_u$.
We will partition $X_u$ into \emph{groups} of size at most $k$, and assign each group a \emph{score}, such that the following property (*) holds: if $a, z \in X_u$ satisfy $a \preceq z$ and belong to different groups, then the group of $z$ must have a higher score than that of $a$.

Given property (*), we may choose a highest-scoring group containing a vertex that reaches $v$, and scan that group in $O(k)$ time to find the topologically last $x$ in the group that reaches $v$. 
It is not hard to show that $x$ must be an LCA of $u,v$ as desired.

For this strategy to be efficient, we  will make sure the range of scores is 
$\polylog(n)$, so that we can find a highest-scoring group for all pairs $u,v$ simultaneously by running $\polylog(n)$ instances of matrix multiplication, one for each possible score. (Without this constraint, one could simply use topological ranks as scores, which are algorithmically less useful.)

Next we describe how to construct such groups and scores.
\paragraph{Scores and anchors.}
In our construction,   each $a \in X_u$ is assigned an \emph{anchor} 
$p_u(a) \in F_{u, a} \coloneqq \{p \in X_u : p \preceq a\}$. 
We assign vertices in $X_u$ with the same score and anchor to the same group.
Then, every group with anchor $p$ lies in $I(p, u)$ and hence has size at most $k$ by definition of $X_u$, as desired.

We now present the construction of scores and anchors, and justify property (*).
Pick a sequence of $\polylog(n)$ sets $M \subseteq V$ such that for each $ F_{u, a}$, there exists some $M$ in that sequence with $|M\cap F_{u,a}|=1$ (random subsets suffice, but the construction can be derandomized); for the first such $M$ in the sequence, we let the unique element of $M\cap F_{u,a}$ be the anchor of $a$.
We define the score of $a$ to be $h_u(a) = \sum_M \min\{2, |M \cap F_{u, a}|\}$.
If $a \preceq z$, then $F_{u, a} \subseteq F_{u, z}$, so $h_u(a) \le h_u(z)$ by monotonicity of each summand.
If, in addition, $h_u(a) = h_u(z)$, then all corresponding summands agree, so the first singleton intersection also agrees, forcing $a$ and $z$ to have the same anchor and hence belong to the same group. This proves (the contrapositive of) property~(*).

The scores and anchors can be easily computed in $n^{9/4 + o(1)}$ total time using $\polylog(n)$ matrix products.

\paragraph{The $k>n^{1/4}$ regime.}
We have sketched the algorithm for handling $k$-short pairs where $k= n^{1/4}$. For larger $k$, we need two additional ideas to keep the running time at $n^{9/4+o(1)}$:
\begin{itemize}
  \item We can no longer afford to scan an entire group, which has size up to $k$.
  Instead, we partition each group in topological order into $O(k/n^{1/4})$ consecutive blocks, each with at most $n^{1/4}$ vertices. Among maximum-score witnesses, we choose one with the largest block index and scan only its block.
  This necessitates a blow-up factor $O(k/n^{1/4})$ for finding the largest block indices, which will be cancelled by the saving in the bullet point below.
    \item  Since all $(k/2)$-short pairs have been answered, every common ancestor $a$ of a remaining pair $(u, v)$ satisfies $|I(a, v)| > k/2$. Therefore we can pick a small hitting set $S$ of size $\tO(n/k)$ for these intervals. Then, the reachability information $R[a,v] = \mathbf{1}[a\preceq v]$ can be factored through some $t \in S$ with $a\preceq t\preceq v$. This allows us to use rectangular matrix products with smaller dimensions to save time.
\end{itemize}

Using these ideas we can handle $k$ up to $n^{1/2}$. For the remaining pairs, we can use a simpler hitting-set-based algorithm, which we omit from this overview.

\subsection{Further related work}
Other work on LCAs in DAGs includes representative LCAs \cite{DashSHC13}, ancestor problems in weighted DAGs \cite{BaumgartEGKN07}, path cover techniques and space-efficient algorithms \cite{KowalukLN08}, algorithms that are fast in practice or for random DAGs \cite{EckhardtMN07}, and new common ancestor problems in trees and DAGs \cite{FischerH10}.
Mathialagan, Vassilevska Williams and Xu \cite{MathialaganVX22} studied listing all LCAs, verifying LCAs and counting LCAs, and proved fine-grained lower bounds for several of these variants.
For example, they gave a randomized $n^{\omega + o(1)}$-time algorithm for listing all LCAs of every pair with exactly one or two LCAs (previously, Kowaluk and Lingas \cite{KowalukL07} achieved this for every pair with a unique LCA).
They also reduced Maximum Witness Product to the verification variant of All-Pairs LCA, where for each vertex pair we must decide whether the given candidate is an LCA of that pair.
This suggests that the verification variant might be more difficult than solving All-Pairs LCA.

\paragraph{Organization.}
\Cref{sec:prelim} contains the preliminaries. \Cref{sec:scores} defines scores and anchors and shows how to compute them. \Cref{sec:algorithm} gives the algorithm and proves \cref{thm:main}. \Cref{sec:open} lists open problems. \Cref{app:derandomization} gives the derandomization used in \cref{sec:scores}.

\section{Preliminaries}\label{sec:prelim}
Let $\tO(\cdot)$ hide $\polylog(n)$ factors.
A running time of $n^{\tau + o(1)}$ means $O(n^{\tau + \varepsilon})$ for every fixed $\varepsilon > 0$.

\paragraph{Graph definitions.}
Let $G = (V, E)$ be the input DAG on $n$ vertices. We fix a topological order (computable in $O(n^2)$ time) and identify $V$ with $\{1, 2, \ldots, n\}$ so that every edge $(x, y)$ has $x < y$. The \emph{last} vertex of a nonempty set $U \subseteq V$ is $\max U$ in this numbering.

For $x, y \in V$, we write $x \preceq y$ if $x = y$ or $G$ contains a path from $x$ to $y$. In this case, we say $x$ \emph{reaches} $y$ and $x$ is an \emph{ancestor} of $y$. The relation $\preceq$ is a partial order, and $x \preceq y$ implies $x \le y$.

Denote the ancestor set of $u$ by $\Anc(u) = \{x \in V : x \preceq u\}$, and the set of common ancestors of $u$ and $v$ by $\CA(u, v) = \Anc(u) \cap \Anc(v)$.
A \emph{lowest common ancestor} (LCA) of $u$ and $v$ is a maximal element of $\CA(u, v)$ with respect to $\preceq$.

Define the \emph{interval} from $u$ to $v$ by
\[
 I(u, v) = \{z \in V : u \preceq z \preceq v\}.
\]

The \emph{reachability matrix} $R \in \{0, 1\}^{V \times V}$ of $G$ has entries
\[
 R[x, y] =
 \begin{cases}
  1 & \text{if } x \preceq y, \\
  0 & \text{otherwise.}
 \end{cases}
\]
In the beginning, we compute $R$ by the standard repeated squaring algorithm \cite{FischerM71,Munro71} in $n^{\omega + o(1)}$ time (see \cref{thm:square}).

For a matrix $A$, a subset $X$ of rows, and a subset $Y$ of columns, let $A[X, Y]$ denote the submatrix of $A$ restricted to these rows and columns.

\paragraph{Matrix multiplication.}
For a field $\mathbb{F}$ and reals $a, b, c \ge 0$, let $\omega_{\mathbb{F}}(a, b, c)$ be the infimum of all $\tau$ such that an $\lceil N^a \rceil \times \lceil N^b \rceil$ matrix and an $\lceil N^b \rceil \times \lceil N^c \rceil$ matrix can be multiplied over $\mathbb{F}$ with $O(N^{\tau})$ arithmetic operations.
Let $\omega_{\mathbb{F}} = \omega_{\mathbb{F}}(1, 1, 1)$.
It holds that $\omega_{\mathbb{F}}(a, b, c) = \omega_{\mathbb{F}}(b, c, a) = \omega_{\mathbb{F}}(c, a, b)$. The bounds below hold over every field, so we drop the subscript.
\begin{theorem}[\cite{OpenAI26b,OpenAI26c}; see also \cite{Lu26,AmanovBZ26,Pass26}]\label{thm:square}
For every field, $\omega = 9/4$.
\end{theorem}
\begin{theorem}[{\cite[Corollary~4.17]{AmanovBZ26} and, in characteristic zero, \cite{Uznanski26}}]\label{thm:rect}
For every field, $\omega(1, 1/2, 1) = 2$.
\end{theorem}

We work on a word RAM with $\Theta(\log n)$-bit words. For integer matrices with $O(\log n)$-bit entries, the arithmetic bounds above translate to the same time bounds up to $n^{o(1)}$ factors (e.g.,~\cite[Appendix~A]{FominPS26}).
In particular, a square product of order $n$ takes $n^{9/4 + o(1)}$ time. A rectangular product of dimensions $n \times n \times \sqrt{n}$ or $n \times \sqrt{n} \times n$ takes $n^{2 + o(1)}$ time.
By the following lemma, the same bounds hold for Boolean products with witnesses.

\begin{lemma}[Witnessed product \cite{AlonGMN92,AlonN96}]\label{lem:witness}
Given Boolean matrices $A \in \{0, 1\}^{N_1 \times N_2}$ and $B \in \{0, 1\}^{N_2 \times N_3}$, one can deterministically compute their Boolean product $C$ and find, for each $(i, j)$ with $C[i, j] = 1$, a \emph{witness} $k$ such that $A[i, k] = B[k, j] = 1$.
The algorithm uses $\polylog(N_1 N_2 N_3)$ integer matrix products of the same dimensions with polynomially bounded input and output entries, plus $(N_1 N_3 + N_1 N_2 + N_2 N_3) \polylog(N_1 N_2 N_3)$ additional time.
\end{lemma}

\section{Scores and Anchors}\label{sec:scores}
Let $\mathcal{F}$ be a family of at most $n^{O(1)}$ nonempty subsets of the vertex set $V$.
In this section, we assign each $F \in \mathcal{F}$ an \emph{anchor} $p(F) \in F$ and a \emph{score} $h(F)$, and state their properties. They will be useful later in \cref{sec:algorithm}.

We assume $\mathcal{F}$ can be implicitly accessed through measurements, where a \emph{measurement} with $M \subseteq V$ returns $|F \cap M|$ for all $F \in \mathcal{F}$. In our applications in \cref{sec:algorithm}, measurements are implemented using fast matrix multiplication.

For $\ell = 0, \ldots, \lfloor \log_2 n \rfloor$, let $\mathcal{F}_{\ell} = \{F \in \mathcal{F} : 2^\ell \le |F| < 2^{\ell + 1}\}$ be the family of sets of \emph{scale} $\ell$.
For each scale $\ell$, we construct a set family $\mathcal{M}_{\ell} \subseteq 2^V$ such that
\begin{enumerate}
  \setlength{\itemsep}{0pt}
  \setlength{\parskip}{0pt}
  \item $|\mathcal{M}_{\ell}| = O(\log n)$.
  \item $|M| = O(n/2^\ell)$ for every $M \in \mathcal{M}_{\ell}$.
  \item $\mathcal{M}_{\ell}$ is \emph{selective} for $\mathcal{F}_{\ell}$, i.e., for every $F \in \mathcal{F}_{\ell}$ there is an $M \in \mathcal{M}_{\ell}$ with $|F \cap M| = 1$.
\end{enumerate}
Note that a uniformly random family satisfying properties~1 and~2 (with suitable parameters) satisfies property~3 with high probability.
We present a derandomized construction using known techniques~\cite{AlonN96,AlonGHP92} in \cref{lem:isolation}.

Define a list $\mathcal{M}$ of subsets of $V$ by concatenating the set families $\mathcal{M}_{\ell} \subseteq 2^V$ in decreasing order of $\ell$ (within each family, order the sets arbitrarily).
For $F \in \mathcal{F}$, let $M_F$ be the first set in the list $\mathcal{M}$ with $|F \cap M_F| = 1$ (which exists by property~3 above), and define the \emph{anchor} $p(F)$ by
\begin{equation}\label{eq:anchor}
 F \cap M_F = \{p(F)\}.
\end{equation}
Define the \emph{score}
\begin{equation}\label{eq:score}
 h(F) = \sum_{M \in \mathcal{M}} \min\{2, |F \cap M|\} \le 2 |\mathcal{M}| = O(\log^2 n).
\end{equation}

Anchors and scores have the following key property:
\begin{lemma}\label{lem:monotone}
If $F, F' \in \mathcal{F}$ and $F \subseteq F'$, then $h(F) \le h(F')$, with equality only if $p(F) = p(F')$.
\end{lemma}
\begin{proof}
Each summand in \eqref{eq:score} is nondecreasing under inclusion, proving $h(F) \le h(F')$. Now suppose $h(F) = h(F')$. Then, the corresponding summands in both summations must agree.
In particular, for every $M \in \mathcal{M}$, we have $|F \cap M| = 1$ if and only if $|F' \cap M| = 1$. Thus $M_F = M_{F'}$ and $\{p(F)\} = F \cap M_F \subseteq F' \cap M_{F'} = \{p(F')\}$, proving $p(F) = p(F')$.
\end{proof}

We bound the number of possible anchors of large sets:
\begin{lemma}\label{lem:anchor-count}
For every $k \ge 1$, $\bigl|\{p(F) : F \in \mathcal{F},\ |F| \ge k\}\bigr| = O((n \log n)/k)$.
\end{lemma}
\begin{proof}
If $|F| \ge k$, then $p(F) \in M_F \in \mathcal{M}_{\ell}$ for some $\ell \ge \lfloor \log_2 k \rfloor$ by property~3 and the definition of $\mathcal{M}$. By properties~1 and~2, there are at most $\sum_{\ell \ge \lfloor \log_2 k \rfloor} O((n \log n)/2^\ell) = O((n \log n)/k)$ such anchors.
\end{proof}


We can efficiently compute the anchors and scores:
\begin{lemma}\label{lem:measurements}
Given measurement access to $\mathcal{F}$, we can deterministically compute $p(F)$ from \eqref{eq:anchor} and $h(F)$ from \eqref{eq:score} for all $F \in \mathcal{F}$, using $\polylog(n)$ measurements and $\tO(n + |\mathcal{F}|)$ additional time in total.
\end{lemma}
\begin{proof}
First partition $\mathcal{F}$ into the families $\mathcal{F}_{\ell}$ using the sizes $|F|$ for all $F \in \mathcal{F}$ obtained from a single measurement with $M = V$.
Then apply \cref{lem:isolation} to each $\mathcal{F}_{\ell}$ to construct the selective family $\mathcal{M}_{\ell}$. Over all $O(\log n)$ scales, this takes $\polylog(n)$ measurements and $\tO(n + |\mathcal{F}|)$ additional time.

Measuring the sets $M \in \mathcal{M}$ gives $M_F$ and $h(F)$ for every $F \in \mathcal{F}$.
The anchors $p(F)$ can be recovered using a simple binary expansion trick: For $i = 0, \dots, \lfloor \log_2 n \rfloor$, let $B_i = \{x \in V : \operatorname{bit}_i(x) = 1\}$.
By measuring $M \cap B_i$ for all $M \in \mathcal{M}$, we recover $\operatorname{bit}_i(p(F)) = |F \cap M_F \cap B_i|$. This takes $O(\log^3 n)$ measurements and $O(n + |\mathcal{F}|)$ additional time per measurement.
\end{proof}

\section{The Algorithm}\label{sec:algorithm}

In this section we present our All-Pairs LCA algorithm, proving \cref{thm:main}. We start with the definition of $k$-short vertex pairs.
\begin{definition}
A pair $(u, v) \in V \times V$ is \emph{$k$-short} if some $a \in \CA(u, v)$ satisfies $|I(a, u)| \le k$ or $|I(a, v)| \le k$.
\end{definition}

Our algorithm answers $k$-short pairs with gradually increasing $k$, by applying the following \cref{lem:round} iteratively and applying \cref{lem:long} in the end.
\begin{lemma}\label{lem:round}
Let $n^{1/4} \le k \le 2n^{1/2}$. Suppose either $k = n^{1/4}$ or all $(k/2)$-short pairs have been answered. We can find an LCA of every unanswered $k$-short pair in $n^{9/4 + o(1)}$ total time.
\end{lemma}

\begin{lemma}\label{lem:long}
For each pair $(u, v)$ that is not $n^{1/2}$-short, we can find an LCA or report that none exists, in $n^{9/4 + o(1)}$ total time.
\end{lemma}

\begin{proof}[Proof of \cref{thm:main}]
For $i = 0, 1, \dots, \lceil \log_2 n^{1/4} \rceil$, apply \cref{lem:round} with $k = 2^i n^{1/4}$ in the $i$-th round.
For $i > 0$, $k > n^{1/4}$, the previous round has already answered all $(k/2)$-short pairs, so the requirement for \cref{lem:round} is satisfied.
The last round has $n^{1/2} \le k < 2n^{1/2}$, so all $n^{1/2}$-short pairs have been answered, and \cref{lem:long} applies to all remaining pairs.
The $O(\log n)$ rounds and the final step take $n^{9/4 + o(1)}$ time in total.
\end{proof}

It remains to prove \cref{lem:round} and \cref{lem:long}.

\paragraph*{Preprocessing $\pi(a, u)$ and $|I(a, u)|$.}
Proofs of both lemmas use the following preprocessing step: Apply \cref{lem:measurements} once to the family $\mathcal{I} = \{I(a, u) : a, u \in V,\ a \preceq u\}$ of nonempty intervals, and write $\pi(a, u)$ for the resulting anchor of $I(a, u)$.
Here, each measurement of $\mathcal{I}$ can be implemented using one integer matrix product in $n^{\omega + o(1)} = n^{9/4 + o(1)}$ time by
\[
 |I(a, u) \cap M| = \bigl(R[V, M] R[M, V]\bigr)[a, u],
\]
where $R$ is the reachability matrix.
We also take $M = V$ above to get all interval sizes $|I(a, u)|$. The preprocessing step takes $n^{9/4 + o(1)}$ time.

\subsection{Short pairs (Proof of \texorpdfstring{\cref{lem:round}}{Lemma \ref{lem:round}})}\label{sec:round}
Fix $k$ as in \cref{lem:round}.
Motivated by the definition of $k$-short pairs $(u, v)$, for each $u \in V$ we focus on the following subset of $u$'s ancestors:
\[
 X_u = \{a \preceq u : |I(a, u)| \le k\}.
\]
Using the precomputed interval sizes, we can compute $X_u$ for all $u \in V$ in $O(n^2)$ total time.

\paragraph*{Groups, blocks, and priorities.}
For each $a \in X_u$, define
\[
 F_{u, a} = X_u \cap \Anc(a).
\]
Apply \cref{lem:measurements} to the family $\mathcal{F} = \{F_{u, a} : u \in V,\ a \in X_u\}$, and denote the score and anchor of $F_{u, a}$ in $\mathcal{F}$ by $h_u(a)$ and $p_u(a)$, respectively.
Since each measurement of $\mathcal{F}$ can be implemented using one integer matrix product in $n^{9/4 + o(1)}$ time by
\[
 |F_{u, a} \cap M| = \bigl(X[V, M] R[M, V]\bigr)[u, a], \qquad \text{where } X[u, x] \coloneqq \mathbf{1}[x \in X_u],
\]
all scores $h_u(a)$ and anchors $p_u(a)$ can be computed in $n^{9/4 + o(1)}$ time by \cref{lem:measurements}.

For each $u$, partition all $a \in X_u$ into \emph{groups} according to $(h_u(a), p_u(a))$. Within each group, order the vertices topologically and partition them into $O(k/n^{1/4})$ consecutive \emph{blocks}, each with at most $n^{1/4}$ vertices.
Define the \emph{priority} of a vertex $a$ in the $j$-th block by $q_u(a) = (h_u(a), j)$; priorities are compared lexicographically.

We can compute the groups, blocks, and priorities for all $u \in V$ in $\tO(n^2)$ total time.

\begin{lemma}\label{lem:priorities}
Each group has at most $k$ vertices, and $\bigl|\{q_u(a) : u \in V,\ a \in X_u\}\bigr| = \tO(k/n^{1/4})$.
\end{lemma}
\begin{proof}
For each $a \in X_u$ in a group with anchor $p = p_u(a)$, since $p \in F_{u, a} = X_u \cap \Anc(a)$, we have $a \in I(p, u)$. So the group has size at most $|I(p, u)| \le k$, where we used $p \in X_u$ and the definition of $X_u$.
Thus, each group has $O(k/n^{1/4})$ blocks.
Together with the score range $h_u(a) = O(\log^2 n)$ from \eqref{eq:score}, this gives the claimed bound on the number of priorities $q_u(a) = (h_u(a), j)$.
\end{proof}

\paragraph*{Priority-maximizing common ancestors.}
The following key lemma shows that given a priority-maximizing common ancestor, we can find an LCA by enumerating the vertices in its block, which is efficient since each block has small size:
\begin{lemma}\label{lem:block}
Let $a \in X_u \cap \Anc(v)$ maximize $q_u(a)$, and let $B \subseteq X_u$ be the block containing $a$. Then $x = \max(B \cap \Anc(v))$ is an LCA of $u$ and $v$.
\end{lemma}
\begin{figure}[!ht]
\centering
\begin{tikzpicture}[
  scale=.9, transform shape,
  vertex/.style={circle, draw=black!75, line width=.7pt, minimum size=17pt, inner sep=0pt, font=\Large},
  other/.style={vertex, draw=black!65, fill=white},
  marked/.style={vertex, draw=teal!65!black, fill=teal!65!black, text=white},
  hypothetical/.style={vertex, draw=orange!70!black, fill=orange!70!black, text=white},
  reach/.style={-{Stealth[length=5pt]}, line width=.75pt, shorten <=1pt, shorten >=1pt},
  group/.style={draw=blue!25!gray, fill=blue!3, line width=.7pt},
  block/.style={rounded corners=3pt, line width=.65pt},
  title/.style={fill=white, inner xsep=4pt, inner ysep=1pt, font=\small}]
  \draw[group] (3.60,0) ellipse [x radius=4.93cm, y radius=1.31cm];
  \draw[group] (7.26,2.94) ellipse [x radius=1.62cm, y radius=.47cm];
  \node[font=\small] at (7.26,2.94) {Another group};
  \draw[block,draw=teal!65!black,fill=teal!4] (-.52,-.57) rectangle (4.84,.57);
  \draw[block,draw=black!50,fill=white] (5.39,-.57) rectangle (7.71,.57);
  \node[title] at (2.16,.57) {Block $B$};
  \node[title] at (6.55,.57) {Later block};
  \node[other] (first) at (0,0) {};
  \node[marked] (a) at (.99,0) {$a$};
  \node[marked] (x) at (3.33,0) {$x$};
  \node[other] (last) at (4.32,0) {};
  \node[hypothetical] (z) at (6.55,0) {$z$};
  \node[vertex,minimum size=23pt] (u) at (10.85,1.61) {$u$};
  \node[vertex,minimum size=23pt] (v) at (10.85,-1.24) {$v$};

  \draw[reach] (8.88,2.94) .. controls (9.80,2.94) and (10.42,2.72) .. (u.92);
  \draw[reach] (first) .. controls (.52,2.58) and (4.1,2.45) .. (u.116);
  \draw[reach] (a) .. controls (1.39,2.18) and (4.3,2.04) .. (u.149);
  \draw[reach] (x) .. controls (3.7,2.03) and (5.16,1.77) .. (u.west);
  \draw[reach] (last) .. controls (4.90,1.54) and (6.8,1.43) .. (u.211);
  \draw[reach] (a) .. controls (1.75,-2.04) and (4.9,-1.67) .. (v.224);
  \draw[reach] (x) .. controls (3.91,-1.46) and (5.9,-1.30) .. (v.west);
  \begin{scope}[orange!65!black]
    \draw[reach] (x) .. controls (3.94,-.63) and (5.69,-.50) .. (z);
    \draw[reach] (z) .. controls (8.05,.41) and (9.05,1.20) .. (u.244);
    \draw[reach] (z) .. controls (8.05,-.41) and (9.05,-.95) .. (v.136);
  \end{scope}
\end{tikzpicture}
\caption{An illustration for the proof of \cref{lem:block}. Arrows denote reachability. The ellipses represent two groups in $X_u$.
Vertex $x$ is the last vertex of block $B$ that can reach $v$.}
\label{fig:block}
\end{figure}
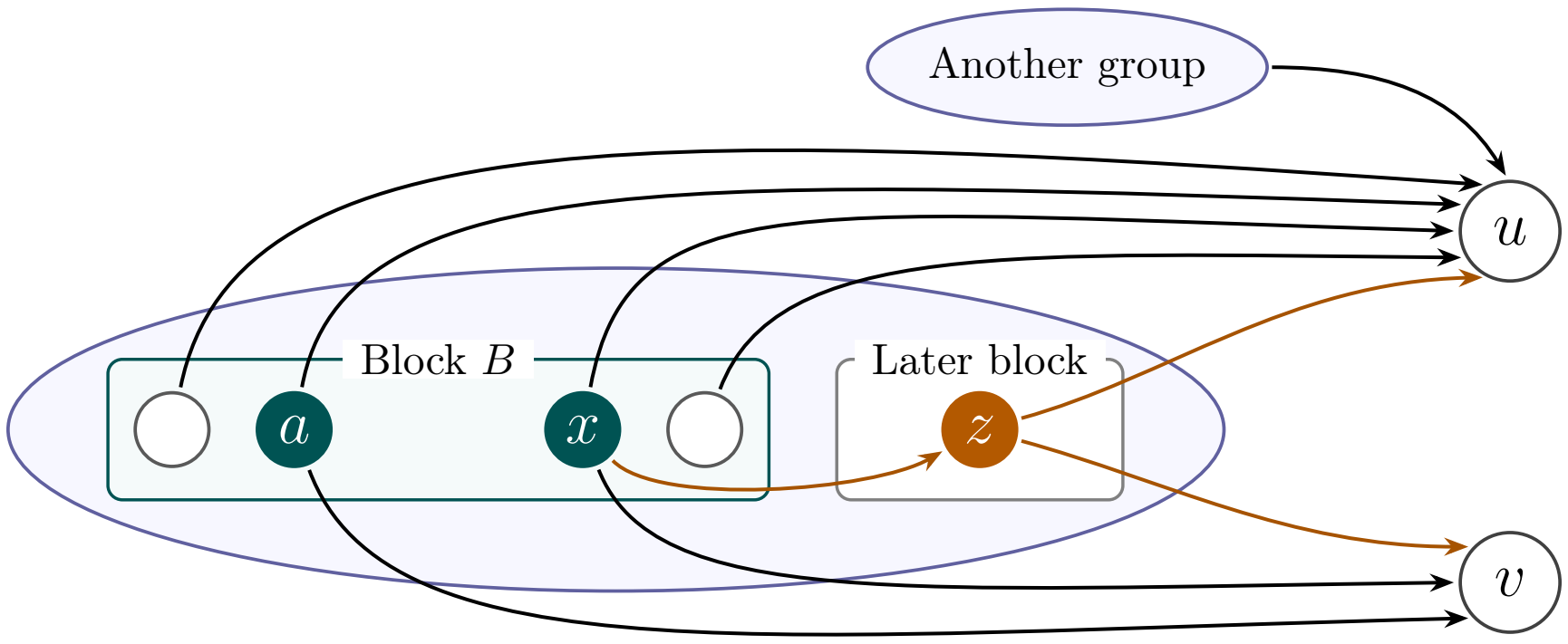
\begin{proof}
Suppose for contradiction that $x$ is not an LCA of $u$ and $v$, so $x \preceq z$ for some $z \in \CA(u, v) \setminus \{x\}$ (see \cref{fig:block}).
Since $x \in X_u$ and $I(z, u) \subseteq I(x, u)$, we have $z \in X_u$ as well.

The vertices $x$ and $a$ belong to the same block $B$, so $q_u(x) = q_u(a)$.
Since $z \in X_u \cap \Anc(v)$, the maximality of $q_u(a)$ gives $q_u(z) \le q_u(a) = q_u(x)$.
Thus $h_u(z) \le h_u(x)$. Then, applying \cref{lem:monotone} to $F_{u, x} \subseteq F_{u, z}$ gives $h_u(x) = h_u(z)$ and $p_u(x) = p_u(z)$, so $x$ and $z$ belong to the same group.

Since $x \preceq z$ and $x \ne z$, we have $x < z$. As $x = \max(B \cap \Anc(v))$ and $z \in \Anc(v)$, $z$ must lie in a later block of the same group. Hence $q_u(z) > q_u(x)$, a contradiction.
\end{proof}

The following lemma finds a common ancestor with prescribed priority simultaneously for every unanswered pair. The speed-up in the large-$k$ case comes from a hitting set argument, which crucially relies on the assumption that the unanswered pairs are not $(k/2)$-short.
\begin{lemma}\label{lem:hit}
Fix a priority $q$. For every unanswered pair $(u, v) \in V \times V$, we can find a vertex of priority $q$ in $X_u \cap \Anc(v)$ or report that none exists, in $n^{5/2 + o(1)}/k$ total time.
\end{lemma}
\begin{proof}
Define the Boolean matrix $B \in \{0, 1\}^{V \times V}$ by
\[
 B[u, a] =
 \begin{cases}
  1 & \text{if } a \in X_u \text{ and } q_u(a) = q, \\
  0 & \text{otherwise.}
 \end{cases}
\]
The witnesses for $(B R)[u, v] = 1$ are precisely the vertices of priority $q$ in $X_u \cap \Anc(v)$.

When $k = n^{1/4}$, it suffices to compute $B R$ with witnesses in $n^{9/4 + o(1)} = n^{5/2 + o(1)}/k$ time by \cref{lem:witness}.

Now suppose $k > n^{1/4}$.
Compute the hitting set $S = \{\pi(a, v) : a, v \in V,\ |I(a, v)| \ge k/2\}$, where the anchors $\pi(a, v)$ are defined before \cref{sec:round} and satisfy $I(a, v) \ni \pi(a, v)$.
By \cref{lem:anchor-count}, $|S| = \tO(n/k)$.

The idea is to route through the hitting set $S$.
For an unanswered pair $(u, v)$, suppose there exists a witness $a$ with $B[u, a] = R[a, v] = 1$. Then, $a \in \CA(u, v)$, and $|I(a, v)| > k/2$ since $(u, v)$ is not $(k/2)$-short by assumption.
Thus $t = \pi(a, v) \in S \cap I(a, v)$. In particular, the Boolean products
\[
 Y = B R[V, S]
\]
and
\[
 Z = Y R[S, V]
\]
satisfy $Y[u, t] = Z[u, v] = 1$.
Conversely, if $t$ is a witness of $Z[u, v] = 1$ and $a$ is a witness of $Y[u, t] = 1$, then $a \preceq t \preceq v$, so $a$ is a witness of $(B R)[u, v] = 1$.

Therefore we can find all answers after computing the Boolean products $Y$ and $Z$ with witnesses (\cref{lem:witness}). The two products have dimensions $n \times n \times |S|$ and $n \times |S| \times n$, where $|S| = \tO(n/k)$ and $k \le 2n^{1/2}$.
By $\omega(1, 1, 1/2) = \omega(1, 1/2, 1) = 2$ (\cref{thm:rect}), the total time is
\[
 \left(1 + \frac{|S|}{n^{1/2}}\right) n^{2 + o(1)} \le \frac{n^{5/2 + o(1)}}{k}. \qedhere
\]
\end{proof}

Now we are ready to finish the proof of \cref{lem:round}.
\begin{proof}[Proof of \cref{lem:round}]
A pair $(u, v)$ is $k$-short if and only if $X_u \cap \Anc(v) \ne \varnothing$ or $X_v \cap \Anc(u) \ne \varnothing$.
We iteratively apply \cref{lem:hit} in decreasing order of priority $q$, considering both $(u, v)$ and $(v, u)$ for each unanswered pair.
Thus for every unanswered $k$-short pair we find a vertex in at least one of the two intersections in some iteration.

Consider the first iteration in which \cref{lem:hit} returns a vertex $a$ for a $k$-short pair $(u, v)$ (or symmetrically, $(v, u)$). Then, $a$ has maximum priority in $X_u \cap \Anc(v)$.
We scan the block $B$ containing $a$ and return the last vertex $x \in B$ with $R[x, v] = 1$.
By \cref{lem:block}, $x$ is an LCA of $u$ and $v$.

For each unanswered $k$-short pair we perform only one block scan. In total, the scans take $O(n^2 \cdot n^{1/4}) = O(n^{9/4})$ time.
By \cref{lem:priorities}, the applications of \cref{lem:hit} take total time
\[
 \underbrace{\tO\left(\frac{k}{n^{1/4}}\right)}_{\text{number of priorities}}
 \cdot \underbrace{\frac{n^{5/2 + o(1)}}{k}}_{\text{time for \cref{lem:hit}}}
 = n^{9/4 + o(1)}. \qedhere
\]
\end{proof}

\subsection{Non-short pairs (Proof of \texorpdfstring{\cref{lem:long}}{Lemma \ref{lem:long}})}\label{sec:long}
Now we compute LCAs for vertex pairs that are not $n^{1/2}$-short.
\begin{proof}[Proof of \cref{lem:long}]
First compute the hitting set
\[
 S = \{\pi(x, y) : x, y \in V,\ |I(x, y)| \ge n^{1/2}\},
\]
where the anchors $\pi(x, y)$ are defined before \cref{sec:round} and satisfy $I(x, y) \ni \pi(x, y)$.
By \cref{lem:anchor-count}, $|S| = \tO(n^{1/2})$.
Compute
\[
 D[s, t] = \max \CA(s, t)
\]
for all $(s, t) \in S \times S$, and then compute
\[
 W[u, t] = \max_{s \in S \cap \Anc(u)} D[s, t]
\]
for all $(u, t) \in V \times S$, straightforwardly in $O(n |S|^2) = \tO(n^2)$ total time (with the convention that $\max \varnothing = -\infty$).

For every pair $(u, v)$ that is not $n^{1/2}$-short, we claim that
\begin{equation}
 \max \CA(u, v) = \max_{t \in S \cap \Anc(v)} W[u, t].
 \label{eqn:maxca}
\end{equation}
Indeed, every finite value on the right-hand side equals $D[s, t]$ for some $s \preceq u$ and $t \preceq v$, so it belongs to $\CA(u, v)$.
Conversely, for any $a \in \CA(u, v)$, both $|I(a, u)|$ and $|I(a, v)|$ are greater than $n^{1/2}$, so their anchors $s = \pi(a, u)$ and $t = \pi(a, v)$ belong to $S$. Since $a \in \CA(s, t)$, we have $a \le D[s, t] \le W[u, t]$. This proves the claim.

It remains to compute the right-hand side of \eqref{eqn:maxca} for all pairs $(u, v)$ that are not $n^{1/2}$-short.
For each $u \in V$, sort $\{t \in S : W[u, t] > -\infty\}$ in nondecreasing order of $W[u, t]$ and partition the list into $\tO(n^{1/4})$ consecutive blocks $B_{u, 1}, B_{u, 2}, \ldots$, each of at most $n^{1/4}$ vertices.
For each block index $j$, compute the Boolean product $Y_j R[S, V]$, where $Y_j \in \{0, 1\}^{V \times S}$ is defined by $Y_j[u, t] = \mathbf{1}[t \in B_{u, j}]$ (taking $B_{u, j} = \varnothing$ if the list for $u$ has fewer than $j$ blocks).

For each pair $(u, v)$ that is not $n^{1/2}$-short, find
\[
 j^* = \max\{j : (Y_j R[S, V])[u, v] = 1\}
     = \max\{j : B_{u, j} \cap \Anc(v) \ne \varnothing\}.
\]
If $j^* = -\infty$, report $\CA(u, v) = \varnothing$.
Otherwise, scan $B_{u, j^*}$ to find $\max_{t \in B_{u, j^*} \cap \Anc(v)} W[u, t]$. By the sorted order, this maximum is exactly \eqref{eqn:maxca}, hence an LCA of $u$ and $v$.

By $\omega(1, 1/2, 1) = 2$ (\cref{thm:rect}), each $n \times |S| \times n$ product takes $n^{2 + o(1)}$ time. Over the $\tO(n^{1/4})$ block indices $j$, the total time for matrix products is $n^{9/4 + o(1)}$.
In addition, for each pair $(u, v)$ we perform at most one scan of a block of size at most $n^{1/4}$, so the total time is $n^{9/4 + o(1)}$ as claimed.
\end{proof}

\section{Open Problems}\label{sec:open}
We showed that All-Pairs LCA can be solved in $n^{\omega + o(1)}$ time, which is optimal up to $n^{o(1)}$ factors under the hypothesis that Boolean matrix multiplication requires $n^{\omega - o(1)}$ time. We conclude with some open problems.
\begin{itemize}
\item \textbf{Listing.} Can our techniques find two distinct LCAs of every pair that has at least two in $n^{\omega + o(1)}$ time? The algorithm of \cite{MathialaganVX22} (with rectangular matrix multiplication bounds of \cite{Uznanski26,AmanovBZ26}) runs in $n^{5/2 + o(1)}$ time.
\item \textbf{Simpler algorithms.} Our algorithm relies on the rectangular bound $\omega(1, 1/2, 1) = 2$. Is there a simpler algorithm for All-Pairs LCA that only uses the $n^{\omega + o(1)}$-time matrix multiplication algorithm as a black box?
Is there a fast combinatorial algorithm, for instance one that is efficient in practice?
\item \textbf{Other intermediate problems.} For several problems solved with fast matrix multiplication, the best known running times are still polynomially above $n^{\omega}$.
These include the $(\max, \min)$-product and all-pairs bottleneck paths in edge-weighted graphs \cite{VassilevskaWY07,DuanP09}, and
maximum witness product and all-pairs bottleneck paths in vertex-weighted graphs \cite{ShapiraYZ07}.
For the latter two problems, \cite{AlmanNV26} recently obtained $O(n^{2.4998668})$ time.
Can the ideas of this paper, such as monotone scores and anchors, help solve any of them?
\end{itemize}

\appendix
\section{Deterministic Construction of Selective Families}\label{app:derandomization}
Recall that $V$ is an $n$-element set, $0 \le \ell \le \lfloor \log_2 n \rfloor$, and $\mathcal{F}_\ell$ consists of at most $n^{O(1)}$ sets $F \subseteq V$ with $2^\ell \le |F| < 2^{\ell + 1}$.
A \emph{measurement} with $M \subseteq V$ returns $(|F \cap M|)_{F \in \mathcal{F}_\ell}$.
A family $\mathcal{M}_\ell \subseteq 2^V$ is \emph{selective} for $\mathcal{F}_\ell$ if for every $F \in \mathcal{F}_\ell$ there exists $M \in \mathcal{M}_\ell$ with $|F \cap M| = 1$.
To construct such a family, we adapt the collision-counting argument of Alon and Naor~\cite[Section~3.1]{AlonN96}.

\begin{lemma}\label{lem:isolation}
We can deterministically construct a selective family $\mathcal{M}_\ell$ of $O(\log n)$ sets, each of size $O(|V|/2^\ell)$, using $\polylog(n)$ measurements and $\tO(|V| + |\mathcal{F}_\ell|)$ additional time.
\end{lemma}
\begin{proof}
It suffices to find an $M \subseteq V$ of size $O(|V|/2^\ell)$ with $|F \cap M| = 1$ for at least $|\mathcal{F}_\ell|/16$ sets $F \in \mathcal{F}_\ell$. By removing these sets and repeating on the remaining sets, we can terminate in $O(\log |\mathcal{F}_\ell|) = O(\log n)$ iterations.

Let $s = \ell + 3$ and $\varepsilon = 1/(16s)$.
Using the almost $k$-wise independent distribution constructed in \cite[Theorem~3]{AlonGHP92}, we can deterministically construct a (multi)set of $O((\log n)^2/\varepsilon^2) = O(\log^4 n)$ vectors $\mathcal{B} \subseteq \{0, 1\}^n$ in $\tO(n)$ time
such that $\Pr_{b \in \mathcal{B}}[b_i = a, b_j = c] \le \alpha \coloneqq 1/4 + \varepsilon$ for all $i \ne j$ and $a, c \in \{0, 1\}$.
We additionally assume $\Pr_{b \in \mathcal{B}}[b_i = 1] = 1/2$ for every $i$; this can be justified by adding the bitwise complement of each vector in $\mathcal{B}$.

We construct the set $M$ in $s$ rounds, each shrinking the current set roughly by a half.
We start with $S_0 = V$.
In round $j$ (where $j \in \{0, \ldots, s - 1\}$), label the elements of $S_j$ as $x_{1, 0}, x_{1, 1}, x_{2, 0}, x_{2, 1}, \ldots$, and for $b \in \mathcal{B}$ let $S(b) = \{x_{i, a} \in S_j : a = b_i\}$ (using only the first $\lceil |S_j|/2 \rceil$ bits of $b$), which keeps one element from each pair $x_{i, 0}, x_{i, 1}$.
(If the last element is unpaired, we keep it when its bit is $0$.)

For a random $b \in \mathcal{B}$, each element is kept with probability $1/2$, two elements of the same pair are never both kept, and two elements of different pairs are both kept with probability at most $\alpha$.
Hence, for any fixed subset $F \subseteq V$, the numbers $t = \lvert F \cap S_j \rvert$ and $t' = \lvert F \cap S(b) \rvert$ satisfy $\mathbb{E}_{b \in \mathcal{B}}[t'] = t/2$ and $\mathbb{E}_{b \in \mathcal{B}}[t' (t' - 1)] \le \alpha t (t - 1)$.

We deterministically choose $b \in \mathcal{B}$ as follows. Define for $0 \le j \le s$ and $S \subseteq V$ the potential
\[
  W_j(S) = \sum_{F \in \mathcal{F}_{\ell}} \bigl(2^{j - s} t_{F, S} - \alpha^{s - j} t_{F, S} (t_{F, S} - 1)\bigr),
  \qquad \text{where } t_{F, S} \coloneqq \lvert F \cap S \rvert.
\]
The two expectations above give
\[
  \mathbb{E}_{b \in \mathcal{B}}[W_{j + 1}(S(b))]
  \ge \sum_{F \in \mathcal{F}_\ell}
  \left(2^{j + 1 - s} \frac{t_{F, S_j}}{2}
        - \alpha^{s - j - 1} \cdot \alpha t_{F, S_j} (t_{F, S_j} - 1)\right)
  = W_j(S_j).
\]
So we let $S_{j + 1} = S(b)$ for a vector $b \in \mathcal{B}$ that maximizes $W_{j + 1}(S(b))$, which can be found using one measurement per vector in $\mathcal{B}$.
In this way the potential $W_j(S_j)$ is non-decreasing in $j$.
Finally, let $M = S_s$.

In $W_0(V)$, the summand of each $F$ is at least $z - 2z^2 \ge 1/16$ where $z = 2^{-s} \lvert F \rvert \in [1/8, 1/4)$; here we used $1 + x \le e^x$ to obtain $\alpha^s = 4^{-s} (1 + 1/(4s))^s \le 4^{-s} e^{s/(4s)} < 2 \cdot 4^{-s}$. Thus $W_0(V) \ge |\mathcal{F}_\ell|/16$.
In $W_s(M)$, the summand of $F$ is $t_{F, M} (2 - t_{F, M})$, which is $1$ if $t_{F, M} = 1$ and at most $0$ otherwise.
Therefore the number of sets $F$ with $\lvert F \cap M \rvert = 1$ is at least $W_s(M) \ge W_0(V) \ge \lvert \mathcal{F}_{\ell} \rvert/16$, as claimed.

Moreover, $\lvert S_{j + 1} \rvert \le \lceil \lvert S_j \rvert/2 \rceil$ in every round, so $\lvert M \rvert \le \lceil 2^{-s} \lvert V \rvert \rceil$ as required.

The coefficients in $W_j$ are rationals of $\polylog(n)$ bits, so the comparisons can be done exactly with polylogarithmic overhead.
Each round takes $\polylog(n)$ measurements and $\tO(\lvert V \rvert + \lvert \mathcal{F}_{\ell} \rvert)$ additional time, and there are $O(\log n)$ rounds in each of the $O(\log n)$ repetitions. This proves the total time bound.
\end{proof}


\providecommand{\noopsort}[1]{}
\AddToHook{cmd/thebibliography/after}{\setlength{\itemsep}{2pt}\setlength{\parsep}{0pt}}
\bibliographystyle{alphaurl}
\bibliography{main}
\end{document}